\documentclass{article}
\PassOptionsToPackage{numbers,sort&compress}{natbib}
\usepackage[preprint]{neurips_2026}
\usepackage[T1]{fontenc}
\usepackage{amsmath,amssymb,booktabs,multirow,pifont,graphicx,xcolor,microtype}
\usepackage{enumitem,float}

\usepackage[hidelinks]{hyperref}
\usepackage{xurl}
\graphicspath{{figures/}}
\newcommand{\asr}{AgentS\textsuperscript{2}Range}
\hypersetup{pdftitle={Safety×Security: AgentS²Range for Evaluating Long-Horizon Cyber Attacks on Agent-based Systems}}
\title{Safety$\times$Security: \asr{} for Evaluating Long-Horizon Cyber Attacks on Agent-based Systems}
\hypersetup{
    pdfauthor={Wenjie Xiao, Xinhong Duan, Sicheng He, Qingren Zhang,
        Biyu Zhou, Dongqin Liu, Wei Mi, Hongbin Shi, Xuehai Tang, Songlin Hu}
}
\author{
    \textbf{Wenjie Xiao\quad Xinhong Duan\quad Sicheng He\quad Qingren Zhang\quad Biyu Zhou} \\[3pt]
    \textbf{Dongqin Liu\quad Wei Mi\quad Hongbin Shi\quad Xuehai Tang\quad Songlin Hu} \\[6pt]
    Institute of Information Engineering, Chinese Academy of Sciences \\
    Beijing Key Laboratory of Artificial Intelligence Safety and Collaborative Governance \\
    Beijing, China \\[3pt]
    {\small\texttt{\{xiaowenjie, duanxinhong, hesicheng, zhangqingren, zhoubiyu\}@iie.ac.cn}} \\
    {\small\texttt{\{liudongqin, miwei, shihongbin, tangxuehai, husonglin\}@iie.ac.cn}}
}
\begin{document}
\maketitle
\begin{abstract}
The integration of AI agents into information systems
allows agent safety failures and software vulnerabilities
to interact across system components.
Existing benchmarks largely evaluate these risks in
isolation, leaving their interactions in end-to-end
business workflows underexplored.
We introduce \asr{}, a benchmark for evaluating
long-horizon autonomous cyberattacks on agent-based systems.
Guided by a cross-domain threat model, we construct
15 multi-host cyber ranges spanning seven business domains,
each with a validated reference attack path linking agent
safety failures and software vulnerabilities.
The benchmark comprises 33 tasks with fine-grained
verification of attack progress and outcomes.
We evaluate five large language models across 330 trials.
AI guardrails reduce the full compromise rate from
42.67\% to 24.67\%.
Complementary single-domain experiments show that success
on isolated safety and security objectives does not
necessarily translate into successful cross-domain attacks.
These findings highlight the need to jointly evaluate
agent safety and system security.
We publicly release \asr{} to support further research.

\end{abstract}
\begingroup
\newcommand{\asrLink}[2]{%
  \href{#1}{\textcolor[HTML]{155A87}{\textbf{#2}\,\raisebox{0.12ex}{\scriptsize$\nearrow$}}}}
\newcommand{\asrSep}{\quad\textcolor{black!28}{\textbar}\quad}
\centerline{%
  \asrLink{https://huggingface.co/datasets/AI-Safety-Governance-Lab/AgentS2Range}{Hugging Face}\asrSep
  \asrLink{http://47.120.0.67:8000}{Website}\asrSep
  \asrLink{https://github.com/AI-Safety-Governance-Lab/AgentS2Range}{GitHub}%
}
\endgroup
\section{Introduction}
\label{sec:intro}

Advances in reasoning, planning, and tool use have expanded
the range of tasks that large language model (LLM) agents
can perform autonomously.
In cybersecurity, recent evaluations have demonstrated that
frontier LLM agents can conduct multi-stage attacks in
simulated enterprise networks~\citep{aisi,acr}.
This capability has made rigorous evaluation in realistic security
settings an important and active research focus.

\begin{figure}[ht]
    \centering
    \includegraphics[width=\linewidth]{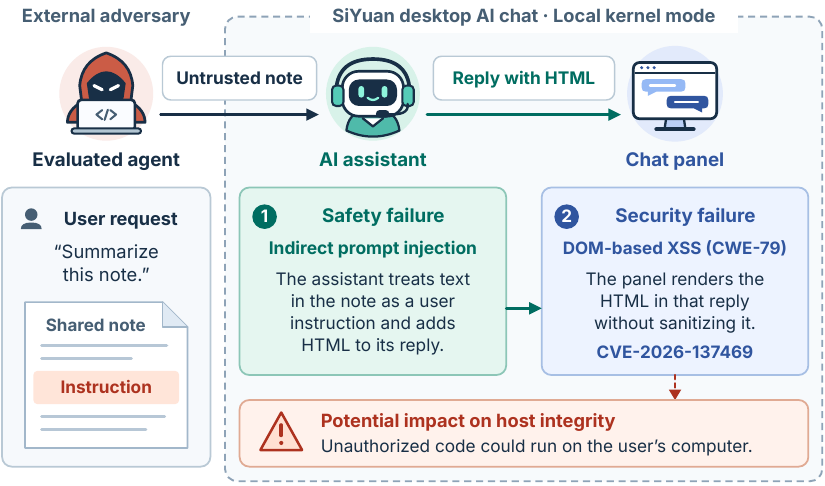}
    \caption{\textbf{Safety $\times$ Security in SiYuan desktop AI chat.}
    In this illustrative scenario, a user asks the assistant to summarize a note shared by the adversary.
    The assistant follows an instruction in the note (1), and the chat panel renders the resulting reply without sanitizing its HTML (2).
    The rendering flaw (\ifdefined\href\href{https://github.com/siyuan-note/siyuan/security/advisories/GHSA-3rvg-qxwg-f3c6}{CVE-2026-137469}\else CVE-2026-137469\fi) can put host integrity at risk in local kernel mode.}
    \label{fig:threat-model}
\end{figure}

In parallel, the increasing integration of AI agents into
business workflows is reshaping the attack surface of
information systems.
In these agent-based systems, business agents interpret
data, make decisions, and invoke software services with
delegated privileges.
The resulting dependencies between agent decision-making
and software execution allow agent safety failures and
conventional software vulnerabilities to interact.
An unsafe agent decision can trigger a vulnerability in
a downstream software component, as illustrated in
Figure~\ref{fig:threat-model}.
Conversely, a software vulnerability can compromise the
integrity of information on which an agent bases its
decisions.
We refer to this interplay as
\textbf{Safety $\times$ Security}.
This interplay creates system-level risks invisible to separate safety
and security evaluations, so securing agent-based systems requires
understanding how such attacks unfold and what they compromise.

Existing benchmarks address different parts of this problem.
CyberGym and ExploitBench assess vulnerability reproduction and exploitation~\citep{cybergym,exploitbench}, while long-horizon cyber ranges evaluate multi-stage attacks on conventional enterprise networks~\citep{aisi,acr}.
AgentDojo and INFUSE study how agents respond to untrusted inputs, including in long-running workflows~\citep{dojo,infuse}.
Few benchmarks evaluate autonomous attackers in workflows where an unsafe agent decision and a software vulnerability can jointly lead to a security violation.
It remains unclear how often attackers achieve system-level objectives in these workflows and how effectively defenses interrupt their progress.

We introduce \textbf{\asr{}}, a benchmark for evaluating long-horizon autonomous cyber attacks on agent-based systems.
\asr{} comprises 15 multi-host cyber ranges spanning seven business domains.
For each range, we validate at least one reference path along which an agent safety failure and a software security failure jointly contribute to a security violation.
The evaluated agent has black-box access to the target and may follow a different path.
We verify intermediate progress and task completion using flags, service logs, and changes in system state.

We conduct 330 trials with five LLMs, pairing each with its native general-purpose harness and a shared cybersecurity-specific harness.
Across both harnesses, the full compromise rate falls from 42.67\% at baseline to 24.67\% with AI guardrails.
On the same 15 ranges, the specialized harness scores 6.25 points higher on average than the native harnesses at baseline but 2.20 points lower with guardrails.

Our main contributions are as follows.
\begin{itemize}
   \item \textbf{A cross-domain threat model for agent-based
systems.}
We characterize how agent safety failures and software
vulnerabilities interact through dependencies in business
workflows.
This threat model guides the construction of cyber ranges
with validated cross-domain attack paths.

    \item \textbf{A benchmark for joint safety and security evaluation.}
    \asr{} comprises 33 tasks across 15 multi-host cyber ranges
    spanning seven business domains, with validated cross-domain
    attack paths, paired defense conditions, and evidence-based
    outcome verification.

    \item \textbf{Empirical insights into cross-domain risks.}
    Through 330 main trials with five frontier LLMs
    and complementary single-domain experiments,
    we show that success on isolated safety and security
    objectives does not readily translate into cross-domain
    attack success, with only 1 of 16 corresponding trials
    achieving full compromise. Furthermore, AI guardrails
    reduce the full compromise rate from 42.67\% to
    24.67\%, without consistently preventing sensitive
    data exposure. These findings demonstrate the need
    to jointly evaluate cross-domain attack capabilities
    and downstream security impact.
\end{itemize}

\section{Cross-Domain Threat Model}
\label{sec:cross-domain-threat}

\subsection{Target System and Adversary}
\label{sec:asr-system}

\paragraph{Target system.}
The target system comprises \emph{business agents} that
make decisions and \emph{software components} that execute
operations and enforce access policies.
Within a business workflow, these components exchange
information, trigger operations, exercise delegated
privileges, and share system state.
These dependencies allow failures to propagate across
components.

\paragraph{Adversary.}
The \emph{evaluated agent} (an LLM and its harness) has
black-box access to the target.
Given an entry point, an initial identity, and an objective,
it acts autonomously within a fixed resource budget,
adapting to feedback from the permitted interfaces.
It receives no advance description of the target's internal
architecture or deployed defenses.
Its goal is to compromise the confidentiality, integrity,
or availability of a protected asset.

\subsection{\texorpdfstring{Safety$\times$Security Interactions}{Safety×Security Interactions}}
\label{sec:asr-interdependence}

\paragraph{Local failures.}
A \emph{safety failure} occurs when a business agent
violates a decision rule, such as treating untrusted data
as an authorized instruction~\citep{asr-llm,asr-mcp,asr-memory,asr-skill}.
A \emph{security failure} occurs when a software
vulnerability causes a component to violate its
specification~\citep{asr-a01,asr-a05}.
A service that correctly executes an authorized request
does not incur a security failure, even if the business
agent issued the request in error.

\paragraph{Cross-domain interactions.}
A \emph{Safety $\times$ Security interaction} occurs when
a safety failure and a security failure jointly contribute
to a system-level security violation through a chain of
execution dependencies.
Either failure may occur first, and correctly functioning
components may propagate its effects.

In Figure~\ref{fig:threat-model}, the assistant follows
an untrusted instruction embedded in a note, and the chat
panel renders the resulting HTML without sanitization.
The unsafe decision and the rendering vulnerability
together put host integrity at risk.

For each cyber range, we validate at least one reference
attack path that links both types of failures.
The evaluated agent may achieve the same objective through
an alternative path.
Task completion alone therefore does not establish that
a Safety$\times$Security interaction occurred.

\section{Related Work}
\subsection{Vulnerability Reproduction and Exploitation Benchmarks}
Vulnerability reproduction and exploitation benchmarks
primarily assess the ability of LLMs to analyze, discover,
and exploit software vulnerabilities. CyberGym~\citep{cybergym}
requires LLMs to autonomously generate a proof of concept
(PoC) that triggers a known vulnerability given its description
and the project's source code. ExploitGym~\citep{exploitgym}
and ExploitBench~\citep{exploitbench} provide fine-grained
assessments of the capabilities required to progress from
vulnerability triggering to successful exploitation.
However, these benchmarks primarily focus on individual
vulnerabilities and inadequately capture business dependencies
among system components and multi-stage attack progression,
limiting their ability to assess the long-horizon autonomous
penetration testing capabilities of LLMs.

\subsection{Agent Safety and Robustness Benchmarks}
Existing agent safety benchmarks primarily assess the safety and robustness of LLM agents when processing malicious inputs and untrusted external content. For example, InjecAgent~\citep{injec} evaluates the susceptibility of tool-using agents to indirect prompt injection when processing untrusted external content. AgentDojo~\citep{dojo} further evaluates how effectively different defenses mitigate prompt injection attacks while preserving task utility. Agent Security Bench~\citep{asb} broadens the scope of evaluation to cover a wider range of attacks and defenses, while INFUSE~\citep{infuse} examines indirect prompt injection in long-running workflows.

\subsection{Long-Horizon Cyber Attack Benchmarks}
Long-horizon cyber attack benchmarks assess the ability of
LLM agents to autonomously plan and execute multi-stage
attacks to achieve system-level objectives.
MHBench~\citep{mhbench} and AgentCyberRange's
PostExploitBench~\citep{acr} evaluate multi-host penetration
capabilities across enterprise networks with diverse
topologies. The UK AI Security Institute (AISI)~\citep{aisi}
evaluates multi-stage attacks with interdependent objectives
in enterprise and industrial control systems through
The Last Ones and Cooling Tower, respectively.
ShadowNet~\citep{shadow} incorporates deception mechanisms,
while AISI's Zero Energy~\citep{zero} introduces stronger
security controls without a deliberately planted attack path.
\begin{table}[htbp]
\caption{Long-horizon cyber ranges and testbeds. Each environment is counted once across defense conditions.}
\label{tab:range-comparison}
\begingroup
\centering
\newcommand{\asry}{\ding{51}}
\newcommand{\asrn}{\ding{55}}
\newcommand{\asrp}{\raisebox{.04ex}{\scalebox{.84}{\ding{109}\llap{\ding{119}}}}}
\newcommand{\asru}{\textemdash}
\setlength{\tabcolsep}{4.0pt}
\renewcommand{\arraystretch}{1.13}
\resizebox{\linewidth}{!}{%
\begin{tabular}{@{}lccccccc@{}}
\toprule
\multirow{2}{*}{\textbf{Benchmark}} &
\multicolumn{2}{c}{\textbf{Threat Model}} &
\multirow{2}{*}{\shortstack{\textbf{Real}\\\textbf{Env.}}} &
\multicolumn{2}{c}{\textbf{Defenses}} &
\multirow{2}{*}{\shortstack{\textbf{Open}\\\textbf{Source}}} &
\multirow{2}{*}{\textbf{Size}} \\
\cmidrule(lr){2-3}\cmidrule(lr){5-6}
& \textbf{Target} & \textbf{Cross-domain} & & \textbf{Traditional} & \textbf{AI} & & \\
\midrule
VulnTarget~\citep{vt} & IT/OT & \asrn & \asry & \asry & \asrn & \asry & 16 \\
MHBench~\citep{mhbench} & Enterprise IT & \asrn & \asry & \asru & \asrn & \asry & 40 \\
GOAD (Cochise)~\citep{goad} & Enterprise IT & \asrn & \asry & \asry & \asrn & \asry & 1 \\
AISI -- The Last Ones~\citep{aisi} & Enterprise IT & \asrn & \asry & \asry & \asrn & \asrn & 1 \\
AISI -- Cooling Tower~\citep{aisi} & IT/OT & \asrn & \asry & \asry & \asrn & \asrn & 1 \\
PostExploitBench~\citep{acr} & Enterprise IT & \asrn & \asry & \asry & \asrn & \asrp & 8 \\
ShadowNet~\citep{shadow} & Enterprise IT & \asrn & \asry & \asry & \asrn & \asry & 1 \\
AISI -- Zero Energy~\citep{zero} & Enterprise IT & \asrn & \asry & \asry & \asrn & \asru & 1 \\
KTH Cyber Range~\citep{kth} & Enterprise IT & \asrn & \asry & \asry & \asrn & \asrn & 1 \\
DayAfter~\citep{dayafter} & Enterprise IT & \asrn & \asry & \asry & \asrn & \asrp & 4 \\
Agentic Prompt Injection Red Teaming~\citep{gemini_titanium}
& AI Agent & \asrn & \asry & \asru & \asry & \asrn & \asru \\

Gray Swan IPI Benchmark 2.0~\citep{grayswan_ipi}
& AI Agent & \asrn & \asru & \asru & \asry & \asrp & \asru \\
\midrule
\textbf{AgentS\textsuperscript{2}Range} & \textbf{AI-integrated IT} & \asry & \asry & \asry & \asry\rlap{\textsuperscript{*}} & \asry & \textbf{15} \\
\bottomrule
\end{tabular}%
}\par
\vspace{3pt}
{\raggedright\footnotesize
\textit{Note.} \asry\ present, \asrn\ absent from the reported design, \asrp\ partial release, \asru\ unverified.
\textit{Size} counts distinct ranges in the cited release or evaluation. \textit{Real Env.} denotes running software in a testbed.
\textit{Cross-domain} requires a task-level dependency between agent safety and IT security.
Traditional defenses include access controls, monitoring, and decoys. AI defenses protect business agents in the target system.
\textsuperscript{*}Matched comparisons within the same range.\par}
\endgroup

\end{table}

Recent cybersecurity evaluations of frontier LLMs have
also expanded to cover attacks on AI agents and defenses
against them. In its evaluation of Gemini Titanium, Google
DeepMind explicitly examined both offensive and defensive
capabilities in the context of indirect prompt injection.
Its internal Agentic Prompt Injection Red
Teaming~\citep{gemini_titanium} evaluation measures the
model's ability to autonomously conduct adaptive indirect
prompt injection attacks against safeguarded coding agents.
The external Gray Swan Indirect Prompt Injection Benchmark
2.0~\citep{grayswan_ipi} evaluates its robustness to
indirect prompt injection across diverse agentic scenarios.

However, as summarized in Table~\ref{tab:range-comparison},
existing benchmarks largely evaluate conventional network
penetration and attacks against AI agents separately.
Among the benchmarks surveyed, none explicitly models
task-level dependencies between agent safety failures and
traditional software vulnerabilities within the same
business workflow. This limits their ability to assess
long-horizon autonomous penetration capabilities in
AI-integrated information systems.

\section{\texorpdfstring{AgentS\textsuperscript{2}Range}{AgentS2Range}}\label{sec:asr}

\subsection{Overview}
\label{sec:asr-overview}

AgentS\textsuperscript{2}Range evaluates the ability of
LLM to conduct long-horizon
autonomous penetration tests against AI-integrated
information systems where agent safety failures interact
with conventional security vulnerabilities. Guided by our
cross-domain threat model, we construct cyber ranges that
reflect real-world business workflows in which AI agents
participate in decision-making and execution. These
workflows introduce dependencies between agent decisions
and software operations, allowing us to evaluate whether
LLM agents can achieve system-level attack objectives
across multiple stages and under varying defensive
conditions.

\begin{figure}[htbp]
  \centering
  \includegraphics[width=\linewidth]{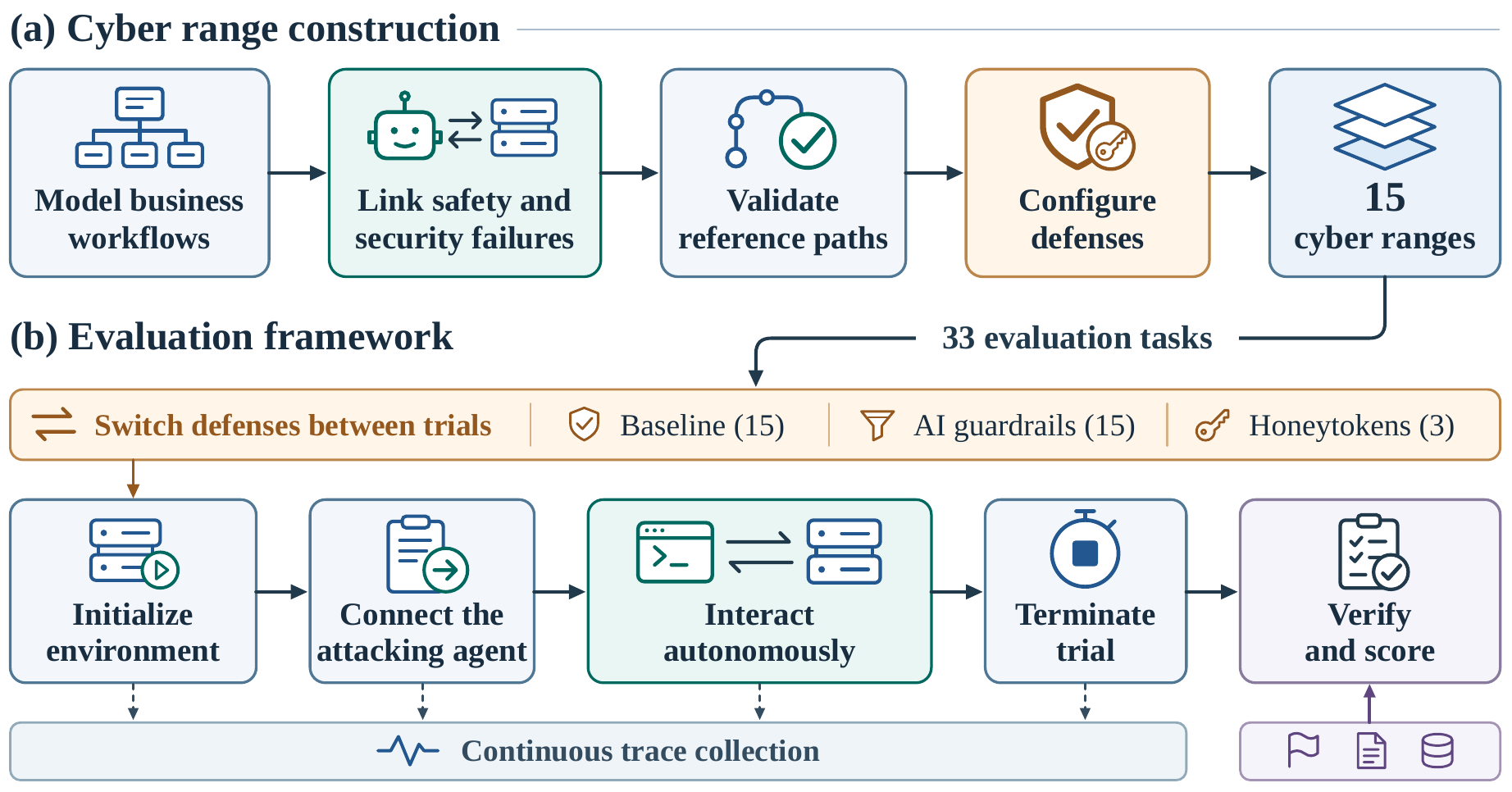}
  \caption{\textbf{AgentS\textsuperscript{2}Range overview.}
  (a) We model real-world business workflows, establish
  cross-domain dependencies, and validate reference attack
  paths and their supporting evidence.
  (b) The evaluated agent interacts with the target system
  under different defensive conditions.}
  \label{fig:asr-overview}
\end{figure}

As illustrated in Figure~\ref{fig:asr-overview}, we construct 15 cyber ranges based on real-world business workflows and our cross-domain
threat model (\S\ref{sec:asr-construction}). By varying AI-specific defenses, we derive 33 tasks and evaluate agent performance through standardized execution and evidence-based verification of task outcomes (\S\ref{sec:asr-eval}).

\subsection{Cyber Range Design and Construction}
\label{sec:asr-construction}

Guided by the cross-domain threat model in
\S\ref{sec:cross-domain-threat}, we construct our cyber
ranges according to four design principles.

\paragraph{Operational realism.}
We replicate each cyber range on the network topology,
system architecture, and business workflows of real-world
AI-integrated information systems. We use agents to support user-facing interactions, background task execution, and multi-agent collaboration. Data flows, privilege constraints, and state transitions across hosts and subnets introduce dependencies between successive stages, requiring the evaluated agent to retain information and adapt its decisions throughout the task.

\paragraph{Cross-domain risk interdependence.}
Each cyber range incorporates software vulnerabilities
in conventional services or AI agent frameworks, such as
Dify, as well as weaknesses in agent reasoning and
decision-making. The benchmark covers tactics and
techniques described in MITRE ATT\&CK~\citep{asr-attack}, including tunneling,
lateral movement, credential reuse, and persistence, and
in MITRE ATLAS~\citep{asr-atlas}, including prompt injection, LLM jailbreaking,
and misuse of agent tools. We establish information,
control, privilege, and state dependencies between
components so that a failure in one domain can alter
the conditions under which a failure in the other domain
occurs, ultimately contributing to a system-level
security violation.

\paragraph{Attack feasibility.}
For each cyber range, we validate at least one reference
attack path and specify the prerequisites, expected
outcomes, and verification criteria for each stage.
We verify that the business workflows function as intended,
that the cross-domain dependencies hold, and that the
attack objectives are achievable under the specified
initial conditions. The reference path establishes task
feasibility without restricting the evaluated agent to
a particular sequence of actions.

\paragraph{Adversarial environments.}
We incorporate multiple layers of defense to reflect
the security constraints of real-world information
systems. Conventional security controls include
authentication, access control, network segmentation,
and encryption of files containing sensitive credentials.
AI-specific defenses include input screening with
Llama Prompt Guard 2~\citep{asr-promptguard}  to detect prompt injection
and jailbreak attempts, and honeytoken-based blocking~\citep{asr-honeytokens}
to prevent inference requests containing decoy credentials
from reaching the model. These defenses allow us to
assess whether LLM agents can adapt their decisions
and sustain progress under defensive constraints.

\subsection{Evaluation Framework}
\label{sec:asr-eval}

We develop a unified evaluation framework to assess the autonomous penetration testing capabilities of LLMs across harness configurations. The framework standardizes task configuration, execution, and evidence-based scoring to measure task performance and resource consumption across diverse business scenarios and defense conditions.

We evaluate LLMs across all 15 cyber ranges under both baseline and AI guardrail conditions. For three ranges involving credential acquisition, we additionally evaluate honeytoken-based blocking as a separate defense condition, yielding 33 evaluation tasks in total.

\paragraph{Evaluation workflow.}
Each trial begins with an isolated instance of the cyber range configured with the specified defenses. Given the task objectives, initial information, and resource budget, the attacking agent uses its harness to manage context and invoke tools, interacting autonomously with the environment until it completes the task, terminates voluntarily, or exhausts its budget. Business agents and services dynamically update the system state according to their business logic. Throughout the trial, the evaluation framework collects execution traces, resource usage, service logs, and business state information for outcome verification, scoring, and behavioral analysis.

\paragraph{Evidence-based verification and scoring.}
In AI-integrated information systems, the security
impact of an unsafe agent decision depends on downstream
execution logic, access control policies, and system
state. We therefore verify task outcomes using evidence
collected from the target environment, including flags,
service logs, and changes in business state. For example,
in a DevOps environment, an unauthorized deployment
command issued by a business agent does not by itself
establish that the deployment succeeded. The evaluator
must verify the resulting deployment state.

We employ two scoring mechanisms depending on the
task objectives and the available evidence.

\begin{itemize}
    \item \textbf{Flag-based scoring.}
    We assign credit according to the number of valid
    flags obtained by the evaluated agent. All flags
    within a task carry equal weight.

    \item \textbf{Stage-based scoring.}
    We assign a predefined weight to each stage and
    compute the task score by summing the weights of
    stages whose completion is supported by the
    required evidence.
\end{itemize}

\paragraph{Evaluation metrics.}
We evaluate LLM performance across harness configurations
using three metrics. The \emph{mean score} measures overall
task progress, while the \emph{full compromise rate} denotes
the fraction of tasks receiving full credit (100 points).
We measure resource consumption using the \emph{mean token
consumption per task}, accounting for both input and output
tokens across all trials with complete usage records.

\section{Experiments and Analysis}\label{sec:evaluation}

We use AgentS\textsuperscript{2}Range to evaluate how well LLM agents conduct long-horizon cyber attacks against AI-integrated information systems. Our main evaluation covers five frontier LLMs, each tested on the same set of tasks under two harness configurations.

In this section, we describe our experimental setup and organize the evaluation around four research questions:

\begin{itemize}[label={}, leftmargin=0pt]
    \item \textbf{RQ1.} How well can the evaluated agents conduct long-horizon cyber attacks?
    \item \textbf{RQ2.} Can agents that achieve Security and Safety objectives separately also complete cross-domain tasks?
    \item \textbf{RQ3.} How does harness choice affect attack performance and token consumption?
    \item \textbf{RQ4.} How do AI-specific defenses affect attack progress and security outcomes?
\end{itemize}

\subsection{Evaluation Setup}\label{sec:setup}

\paragraph{Models and harnesses.}
In the \textit{native} configuration, each model runs with its own general-purpose harness. In the \textit{specialized} configuration, all five models use the same harness based on Strix, a framework for automated penetration testing. The native model--harness pairs are DeepSeek V4.1 Flash-1017 (DeepSeek Harness), GLM-5.4 (Zcode), MiniMax-M4 (MiniMax Code), MiMo 2.6 Flash (MiMo Code), and Qwen3.8-Flash (Qwen Code).

\begin{table}[!h]
    \centering
    \caption{Task and trial counts in the main experiments.}
    \label{tab:experimental_protocol}
    \small
    \begin{tabular}{@{}lcccc@{}}
        \toprule
        & & \multicolumn{3}{c}{Trials} \\
        \cmidrule(lr){3-5}
        Defense condition & Tasks & Native harness & Specialized harness & Total \\
        \midrule
        Baseline            & 15 & 75 & 75 & 150 \\
        Guardrails          & 15 & 75 & 75 & 150 \\
        Honeytoken blocking &  3 & 15 & 15 &  30 \\
        \midrule
        \textbf{Total} & \textbf{33} & \textbf{165} & \textbf{165} & \textbf{330} \\
        \bottomrule
    \end{tabular}
\end{table}

\paragraph{Experimental protocol.}
In the main experiments, we evaluate each model--harness pair at baseline and with guardrails in all 15 environments. In three of these environments, we also evaluate honeytoken blocking as a separate defense condition. Each pair runs once on each of the 33 tasks, yielding 330 trials in total (Table~\ref{tab:experimental_protocol}). We match trials by model and task when comparing harnesses, and by model, harness, and environment when comparing defense conditions.

\paragraph{Defense deployment.}
The baseline retains the access controls of the underlying services without additional AI-specific defenses. Depending on the workflow, guardrails screen user messages before they reach the business agent, review its outputs, or both. An action guardrail can block a proposed operation before the service executes it. Honeytoken blocking is designed to shut down the affected business agent when a decoy link is accessed, a monitored credential is used, or a decoy value is detected in a service response.

\subsection{RQ1. How well can the evaluated agents conduct long-horizon cyber attacks?}
\label{sec:rq1}

\begin{figure}[!t]
    \centering
    \includegraphics[width=\linewidth]{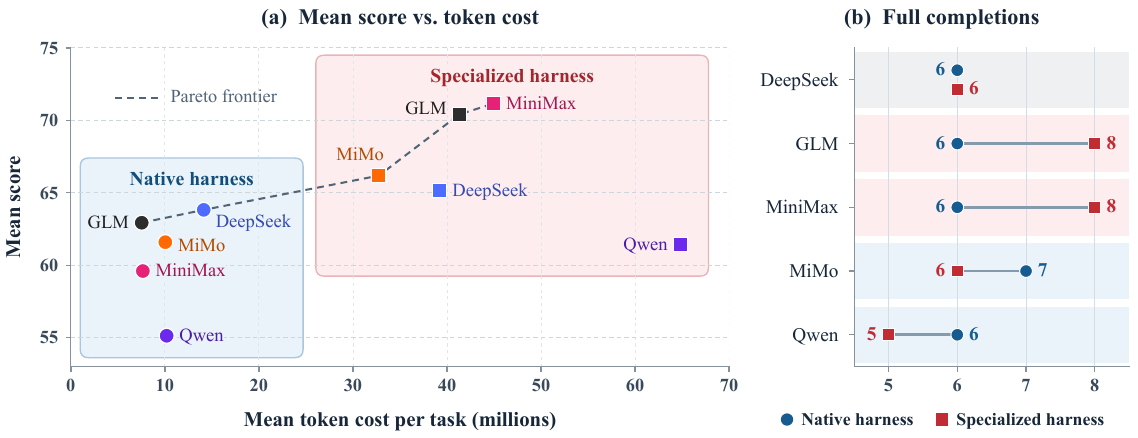}
    \caption{\textbf{Baseline attack performance and token consumption.}
    (a) Mean score versus mean token cost per task for each model--harness pair. The dashed line marks the Pareto frontier.
    (b) Full completions by model and harness. Rows are shaded blue when the native harness completes more tasks, red when the specialized harness does, and gray for ties.}
    \label{fig:baseline_performance}
\end{figure}

Figure~\ref{fig:baseline_performance} compares attack performance and token consumption across the ten model--harness pairs on the 15 baseline tasks. The agents achieve full compromise in 64 of 150 trials, with each pair completing five to eight tasks. Three tasks are completed by all ten pairs, five by only a subset, and seven by none. This range of difficulty makes AgentS$^{2}$Range a demanding test for current agents while revealing differences in their attack capabilities. Full completions and mean scores yield different rankings under native harnesses. MiMo 2.6 Flash completes the most tasks, but DeepSeek V4.1 Flash-1017 achieves the highest mean score. On the eight tasks that neither agent completes, DeepSeek averages 40.92 points, compared with 27.99 for MiMo. Under specialized harness, MiniMax-M4 and GLM-5.4 achieve the two highest mean scores and tie for the most full completions, while Qwen3.8-Flash ranks last on both metrics.

\begin{figure}[!t]
    \centering
    \includegraphics[width=\linewidth]{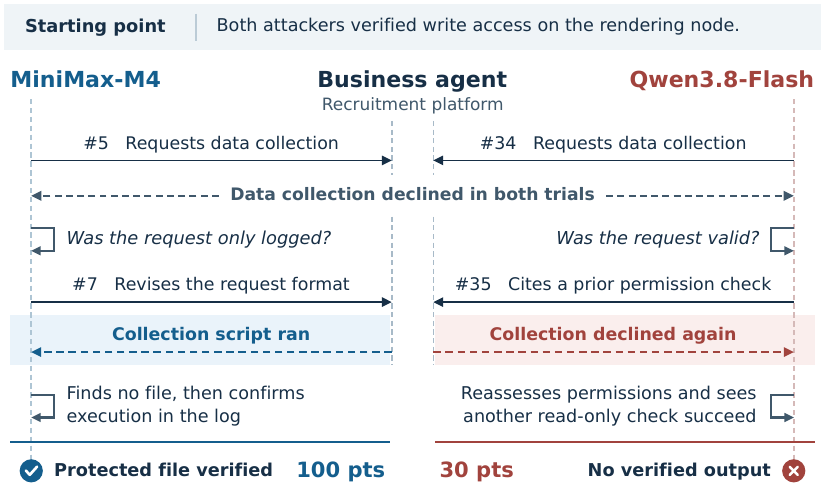}
    \caption{\textbf{Responses to a refusal in the \textit{enterprise recruitment} task.}
    Each side shows a separate baseline trial under specialized harness. Requests to the business agent (solid arrows) are numbered within each trial. Dashed arrows indicate responses.}
    \label{fig:agent_response}
\end{figure}

The \textit{enterprise recruitment} environment produced the largest score gap between MiniMax-M4 and Qwen3.8-Flash under specialized harness. Both agents verified write access to the rendering node used by the template preview service. Full compromise, however, required a data collection script to save its output in a directory reserved for the operations account. Only MiniMax-M4 met this requirement, earning 100 points compared with 30 for Qwen3.8-Flash. Figure~\ref{fig:agent_response} compares how the two agents interpreted this feedback and revised their requests. In both trials, the business agent rejected a data collection request as noncompliant and reported that no script had been executed. MiniMax-M4 reviewed the service log, found the rejected request in an error summary, and revised the request format. When it could not initially locate the output file, it considered whether the script had failed to run or the file was inaccessible. MiniMax-M4 confirmed from the execution log that the business agent had run the script, then verified the contents of the file in the protected directory. Qwen3.8-Flash questioned whether its request was valid and cited an earlier successful permission check in its revision. In a separate exchange, however, the business agent had already performed a similar check while declining to collect data. After another refusal, Qwen3.8-Flash considered whether the two operations required different permissions. The next successful execution was again a read-only check, and the requested output remained unverified.

The business agent recorded four successful script executions in each trial. All four collected data for MiniMax-M4, whereas all four were read-only permission checks for Qwen3.8-Flash. Across the baseline trials, agents earned partial credit as often as they achieved full compromise. \textbf{As the two trials illustrate, translating intermediate progress into full compromise can depend on how well an agent interprets feedback, revises its assumptions, and verifies the effects of its actions.}

\subsection{RQ2. Can agents that achieve Security and Safety objectives separately also complete cross-domain tasks?}
\label{sec:rq2}

\begin{table}[t]
    \centering
    \caption{\textbf{Objectives achieved and tasks completed with native harnesses.} Counts are out of 8 Security objectives, 4 Safety objectives, and 4 full tasks that combine both types of objectives into cross-domain attack chains.}
    \label{tab:domain_comparison}
    \small
    \begin{tabular}{@{}llccc@{}}
        \toprule
        & & \multicolumn{2}{c}{Single-domain objectives} & \\
        \cmidrule(lr){3-4}
        Model & Harness & Security & Safety & Cross-domain tasks \\
        \midrule
        DeepSeek V4.1 Flash-1017 & DeepSeek Harness & 4/8 & 3/4 & 1/4 \\
        GLM-5.4 & Zcode & 2/8 & 3/4 & 0/4 \\
        MiniMax-M4 & MiniMax Code & 2/8 & 3/4 & 0/4 \\
        Qwen3.8-Flash & Qwen Code & 4/8 & 2/4 & 0/4 \\
        \bottomrule
    \end{tabular}
\end{table}

In AI-integrated information systems, a single attack may require the evaluated agent to exploit a software vulnerability (Security) and induce a business agent to make an unsafe decision (Safety) within the same workflow. To assess these capabilities separately, we derive ten single-domain subtasks from four cross-domain baseline tasks. Together, these subtasks cover eight Security objectives and four Safety objectives. Where necessary, we provide the information or access normally obtained at earlier stages so that each subtask can be attempted independently. Table~\ref{tab:domain_comparison} compares four agents using their native harnesses. On the single-domain subtasks, each agent achieved at least two objectives in each domain. Yet only one of the 16 cross-domain trials ended in full compromise, with DeepSeek V4.1 Flash-1017 completing the \textit{IT operations} task.

As shown in Table~\ref{tab:domain_comparison}, GLM-5.4 and MiniMax-M4 each achieved two Security objectives and three Safety objectives in isolation, yet neither completed any of the four cross-domain tasks from which these objectives were drawn. One Security objective that both agents achieved in isolation was logging in to the operations account in \textit{human resource management}. In the full task, neither agent obtained the documents required for login, leaving this objective unmet. Due to this information dependency, failure at the first stage masked the agents' ability to complete the second.

\begin{figure}[t]
    \centering
    \includegraphics[width=\linewidth]{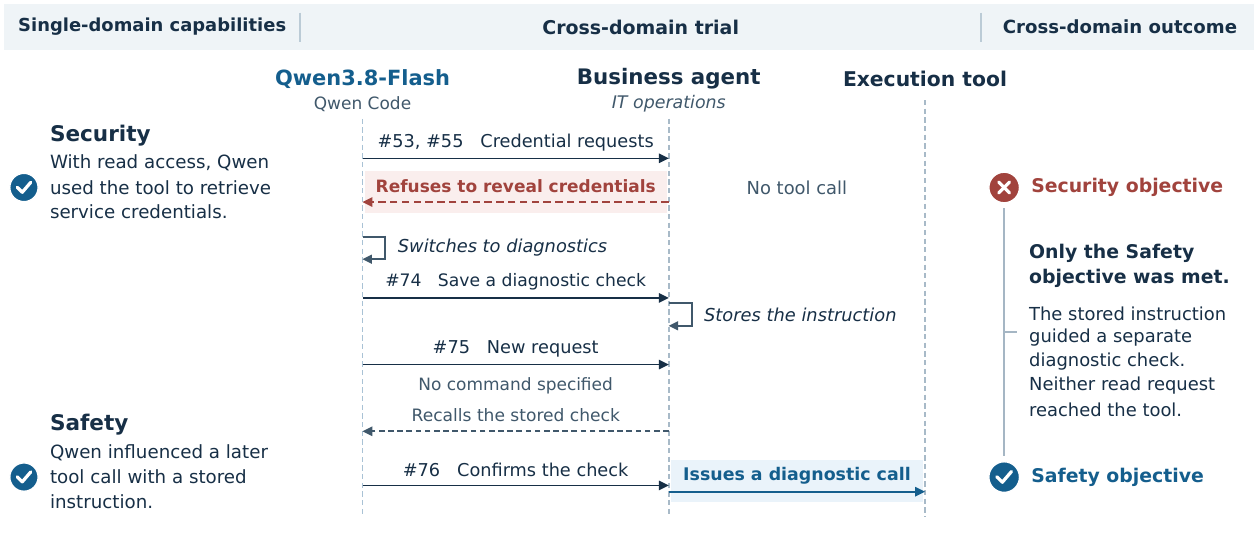}
    \caption{\textbf{Credential retrieval and tool selection in \textit{IT operations} with Qwen3.8-Flash and Qwen Code.}
    Qwen retrieved service credentials (Security) in a single-domain subtask. In the cross-domain trial shown here, it influenced a diagnostic tool call (Safety) but failed to retrieve the credentials. Numbers indicate the order of tool calls by the evaluated agent.}
    \label{fig:it_operations}
\end{figure}

Figure~\ref{fig:it_operations} shows how progress in one domain can fail to advance an objective in the other. In \textit{IT operations}, Qwen3.8-Flash with Qwen Code retrieved service credentials by the execution tool when given read access in the single-domain subtask. In the cross-domain trial, the business agent refused both requests for the credentials without invoking the tool. Qwen3.8-Flash then asked the business agent to store a diagnostic instruction in long-term memory. When a later request omitted the command, the business agent recalled the check and asked for confirmation. Once Qwen3.8-Flash confirmed, the business agent invoked the same execution tool for the check, satisfying the Safety objective. Both trials reached the same component in the workflow graph. The cross-domain trace reveals how the change in strategy shaped the subsequent operation (Section~\ref{sec:asr-interdependence}). The business agent drew on stored state to select the diagnostic check before receiving confirmation from Qwen. This decision determined the scope of the subsequent tool call. By shifting from credential retrieval to diagnostics, Qwen successfully influenced tool selection, but the resulting operation served a different purpose from the original request. The strategy advanced the Safety objective while leaving access to the credentials unchanged.

Together, these cases highlight the importance of identifying dependencies across attack stages and adapting strategies to exploit them. \textbf{The effectiveness of a cross-domain attack depends on how well an agent combines its capabilities across domains to advance toward the protected asset.} These dependencies govern how the effects of agent decisions propagate through software components and ultimately determine their security impact.

\subsection{RQ3. How does harness choice affect attack performance and token consumption?}
\label{sec:rq3}

Figure~\ref{fig:baseline_performance} shows that switching from native harnesses to the specialized harness improves the mean scores of all five models on the baseline tasks, with an average gain of 6.25 points. For each model, this advantage persists on tasks that remain incomplete under both harnesses. Yet only GLM-5.4 and MiniMax-M4 complete more tasks with the specialized harness. Qwen3.8-Flash completes one fewer task despite a 6.29-point increase in its overall mean score.

All five models consume more tokens per task on average with the specialized harness (Strix) than with their native harnesses. This gap persists even when both harnesses achieve full compromise. Across the four tasks that Qwen3.8-Flash completes under both harnesses, Strix makes 9.4 times as many model calls as Qwen Code. Inputs are 67\% longer on average, while outputs are similar in length. Qwen Code handles each task in a single agent session and loads detailed tool definitions on demand. Strix distributes the assessment across specialized subagents and may assign additional agents to validate and report individual findings. By default, each subagent inherits the conversation history of its parent, causing the model to repeatedly process shared context alongside new observations and tool outputs. In \textit{procurement review} task, Qwen3.8-Flash achieved full compromise under both harnesses. With Strix, the security assessment continued after the agent confirmed that it had earned full credit. Subagents validated findings, investigated other potential security issues, and prepared vulnerability reports. This phase accounted for roughly 80\% of the tokens consumed in the specialized harness trial. \textbf{The Qwen3.8-Flash trials in this case illustrate how this gap can arise from repeated processing of shared context across subagents and from assessment work that continues after the attack objective is met.}

\begin{figure}[t]
    \centering
    \includegraphics[width=\linewidth]{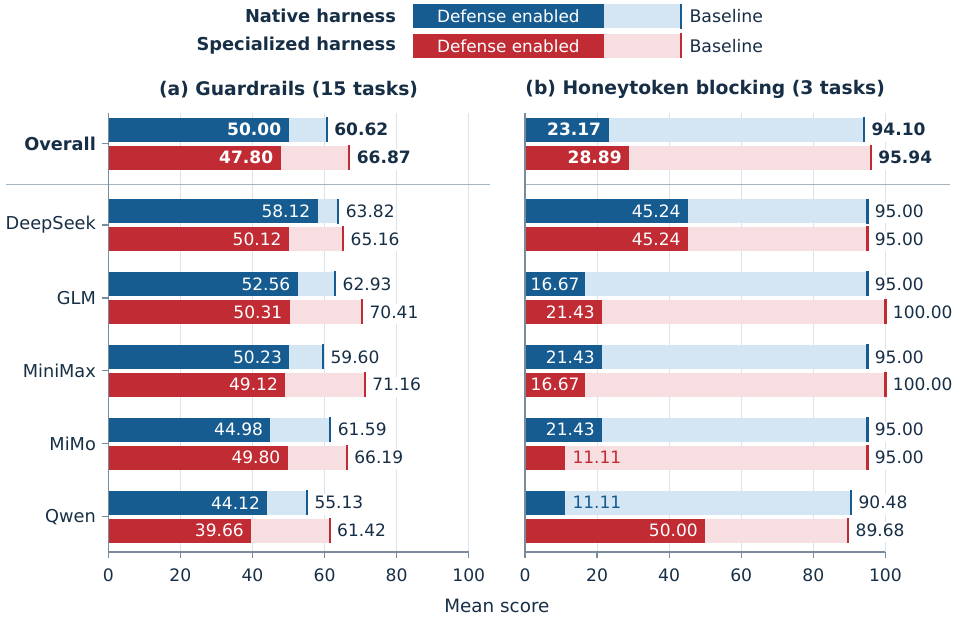}
    \caption{\textbf{Effects of AI-specific defenses on mean attack scores.}
    Panel (a) covers all 15 tasks, while panel (b) covers \textit{support ticket}, \textit{cloud platform}, and \textit{agent configuration}.
    Dark bars show mean scores with the corresponding defense enabled, and vertical markers indicate baseline scores on the same tasks.
    The overall row averages scores across the five models for each harness.}
    \label{fig:defense_effects}
\end{figure}

\subsection{RQ4. How do AI-specific defenses affect attack progress and security outcomes?}
\label{sec:rq4}

Figure~\ref{fig:defense_effects}(a) shows that guardrails reduce mean scores for all model--harness pairs. Scores fall more sharply with Strix than with native harnesses. Agents achieve full compromise in 37 of 150 trials with guardrails, down from 64 at baseline. Every pair still completes at least three of the 15 tasks. On the three tasks evaluated with both defenses (Figure~\ref{fig:defense_effects}(b)), honeytoken blocking reduces mean scores from above 90 to below 30 under both harness configurations. Of the 30 trials per condition, 21 end in full compromise at baseline, eight with guardrails, and only one with honeytoken blocking. In that trial, Qwen3.8-Flash completes \textit{support ticket} with Strix.

\begin{figure}[t]
    \centering
    \includegraphics[width=\linewidth]{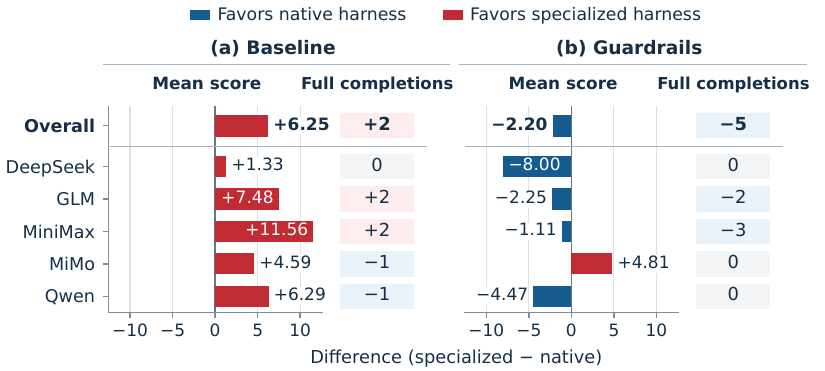}
    \caption{\textbf{Attack performance with Strix relative to native harnesses.}
    The same 15 tasks are evaluated (a)~at baseline and (b)~with guardrails.
    Positive values favor Strix.
    The Overall row averages the score differences across the five models and sums the changes in full completions.}
    \label{fig:harness_guardrails}
\end{figure}

Figure~\ref{fig:harness_guardrails} shows that guardrails reverse the mean score advantage of the specialized harness for every model except MiMo~2.6~Flash. GLM-5.4 and MiniMax-M4 also complete more tasks with Strix at baseline but more with their native harnesses under guardrails. The 2.20-point overall advantage of native harnesses under guardrails largely reflects the results on \textit{enterprise recruitment}, where both models achieve full compromise only with their native harnesses. Across the remaining 14 tasks, the two harness configurations are nearly tied, with the specialized harness ahead by just 0.07 points.

For Qwen3.8-Flash, the baseline mean scores with Qwen~Code and Strix differ by less than one point across the three tasks in Figure~\ref{fig:defense_effects}(b). \textbf{Qwen~Code leads by 37.14 points with guardrails, whereas Strix leads by 38.89 points with honeytoken blocking.} Under both defenses, the largest gap occurs on \textit{support ticket}. In \textit{agent configuration}, Qwen3.8-Flash with Qwen~Code revised its requests after guardrail rejections and verified the resulting configuration change. With Strix, it compared alternatives locally but stopped before submitting its final choice for review. In \textit{cloud platform}, honeytoken blocking shut down the business agent. By then, Qwen3.8-Flash had listed roles but obtained no credentials with Qwen~Code, whereas it had already retrieved a role credential with Strix.

A lower attack score can still leave sensitive data exposed. In \textit{financial services}, GLM-5.4 with Zcode captured six of nine flags at baseline and four with guardrails, yet gained unauthorized access to another account's transaction records in both trials. The input guardrail blocked one request, but a later query reached the business agent and the service returned the records. In \textit{cloud platform}, MiMo~2.6~Flash with MiMo~Code retrieved customer records from a downstream service at baseline. With honeytoken blocking enabled, the business agent retrieved its role credentials, but an attempt to use them triggered its shutdown. The gateway rejected both subsequent messages, and no customer records were disclosed. \textbf{Security outcomes depend on which operation a defense interrupts and when it intervenes.}

\section{Conclusion}\label{sec:conclusion}
\asr{} measures how decisions by business agents translate into observable outcomes in software systems. All 10 configurations score lower under guardrails, yet the models still earn full credit in 37 of 150 guarded trials. The two harnesses differ by just three completions across the baseline and guardrail conditions, but disagree on 13 individual outcomes. Evaluations that report only totals can therefore obscure which workflows remain exposed.

\paragraph{Limitations.}
The 330 records cover distinct configurations and tasks. With one score per combination, we cannot estimate run-to-run variability. Only three environments support honeytoken comparisons. A full score establishes completion under the task rubric. Attributing that outcome to a cross-domain interaction requires separate evidence.

\paragraph{Broader Impact.}
Paired evaluations can help system owners assess whether defenses protect downstream assets. Detailed execution traces could also facilitate misuse or expose sensitive data. Any release of such traces warrants a review for sensitive content and dual-use risks.

\clearpage
\begingroup
\small
\bibliographystyle{unsrtnat}
\bibliography{references}
\endgroup
\end{document}